# From Binary to Source Code: Measuring LLMs Reverse Engineering Capabilities on Obfuscated Binaries

David Schmidt[*], Patrick Felbauer[*], Gabriel Gegenhuber[‡], Philip König[*], Sebastian Raubitzek[§], Georg Goldenits[§], Sebastian Schrittwieser[*]

[*]University of Vienna, [†]CDL AsTra

[‡] Interdisciplinary Transformation University (IT:U)

[§] SBA Research, Austria

***Abstract*—Software obfuscation protects intellectual property in Man-at-the-End (MATE) settings. Recent advances in Large Language Models (LLMs) challenge the protection that obfuscation provides by making automated reverse engineering increasingly effective. However, the extent to which obfuscation of native binaries withstands deobfuscation by frontier LLMs is unclear.**

**In this paper, we systematically evaluate the capability of a frontier LLM, GPT 5.5, to reconstruct obfuscated native binaries. We construct a benchmark dataset of 40 C programs augmented with `backdoor` functionality, enabling us to distinguish complete semantic reconstruction from solutions that reproduce only parts of the program's algorithm. We apply 18 Tigress obfuscation options individually and in pairs, and provide the model with access to the Ghidra and Binary Ninja decompilers through Model Context Protocol (MCP). We evaluate the reconstructed programs based on syntactic correctness, semantic correctness, code simplification, and similarity to the original source code.**

**With extra-high reasoning effort, the model reconstructs functionally equivalent programs for up to 91.7% of the evaluated binaries. Virtualization provides the strongest protection and reduces the execution pass rate to 78.8%. Ghidra and Binary Ninja achieve similar overall reconstruction performance, but Ghidra's settings require up to 59.7% more tokens. Layering transformations can further reduce reconstruction success, although the resulting protection depends on the selected techniques and the order in which they are applied. Overall, our results show that frontier LLMs substantially weakens the protection provided by obfuscation. At the same time, virtualization and selected combinations of transformations continue to provide measurable resistance against automated LLM-based reverse engineering.**

***Index Terms*—Code obfuscation, reverse engineering, large language models (LLMs), Tigress, Ghidra, Binary Ninja**

## I. Introduction

Obfuscation plays a central role in protecting the intellectual property of software assets. In Man-at-the-End (MATE) settings, software vendors use obfuscation to increase the effort that attackers must invest to understand, modify, or reproduce a program. On the other hand, malware authors apply these techniques to conceal malicious behavior and hinder security analysis. Obfuscation, therefore, creates an inherent tension between protecting legitimate software against unauthorized analysis and shielding malicious code from security analysts.

Researchers have explored both sides of the arms race of obfuscation [1]. Prior work has introduced obfuscation techniques that aim to resist program analysis and protect intellectual property [2], [3], [4], [5]. Other work has developed analysis and deobfuscation techniques that recover program semantics despite these transformations [6], [7], [8], [9].

Historically, reverse engineers needed substantial expertise, manual effort, and time to analyze complex obfuscated binaries. However, recent advances in Large Language Models (LLMs) also transform reverse engineering [10], [11]. Anthropic reports that Claude Mythos can reverse engineer exploits for closed source software and transform known vulnerabilities into working exploits [11]. Similarly, the DecBench leaderboard, which evaluates how accurately decompilers recover source code, shows that LLM-based approaches outperform all decompilers included in the benchmark [10]. Further, Chen et al. [12] created a benchmark that demonstrated that LLMs can effectively deobfuscate Java Script (JS) programs. Native binaries, however, differ from JS in several properties that directly affect reverse engineering with LLMs. JS retains structured syntax, literals, identifiers, and source-level control structures that resemble the data on which general-purpose LLMs trains. In contrast, compilation removes identifiers and type information, translating structured control flow into low-level jumps. Obfuscation amplifies these challenges by transforming data and control flows, introducing opaque computations, and combining multiple transformations within the same program. Consequently, results for JS do not establish whether LLMs can reverse engineer obfuscated native binaries.

In this work, we measure how effectively obfuscation protects native binaries against reverse engineering with a frontier LLM, GPT 5.5. Therefore, we construct a benchmark of 40 C programs that implement common algorithms and contain additional `backdoor` functionality. This functionality allows us to distinguish complete semantic reconstruction from outputs that merely reproduce the expected algorithm. We apply 18 Tigress transformations [4] and evaluate whether an LLM reconstructs syntactically and semantically correct source code. Overall, we answer *RQ1: To what extent does obfuscation still protect native binaries against LLM-based reverse engineering?*

To analyze binaries, we provide the LLM with access to the state-of-the-art binary analysis frameworks Binary Ninja [13]

and Ghidra [14]. Both tools expose different code representations that can help the LLM reason about the overall program functionality. We connect them with Model Context Protocol (MCP) to the LLM, which we run via Codex, and compare the resulting program reconstructions. This comparison allows us to answer *RQ2: How does the choice of decompiler affect LLM-based reverse engineering results?*

We further apply pairs of obfuscation techniques to determine whether layering increases protection beyond the effect of individual transformations, and answer *RQ3: How does layering obfuscation techniques affect LLM-based reverse engineering results?*

Overall, we evaluate the reconstructed programs based on syntactic correctness, semantic correctness, code simplification, and similarity to the unobfuscated source code. Together, these metrics capture whether the model produces valid C code, preserves the original program behavior, and removes complexity introduced by obfuscation.

In summary, we make the following core contributions:

- We create a benchmarking dataset for evaluating LLM-based reverse engineering of obfuscated binaries. The dataset contains 40 program sources, which we obfuscate using 18 obfuscation options. In addition, we construct two obfuscation layer samples. Resulting in a total of 12,120 samples;
- We show that LLMs reconstruct functionally equivalent programs for up to 91.7% of the evaluated binaries with extra-high reasoning effort. However, specific obfuscation techniques remain challenging, e.g., `virtualization` reducing the success rate down to 78.8%;
- We demonstrate that Binary Ninja and Ghidra achieve similar overall reverse engineering performance, while Binary Ninja's setup requires up to 59.7% fewer tokens;
- We show that layering obfuscation techniques can further increase protection against LLM-based reverse engineering, but its effectiveness strongly depends on the specific combination of techniques.

To enable reproducibility and facilitate future work, we make our source code, benchmark dataset, and evaluation artifacts publicly available.

## II. Threat Model

The study of code obfuscation requires considering two different perspectives and corresponding threat models:

1) From an industrial perspective, software vendors apply obfuscation in MATE settings to protect intellectual property and increase the cost of unauthorized analysis. In these settings, the program executes on an untrusted client, granting attackers full access to the distributed binary and enabling them to deobfuscate it and reverse engineer its functionality. An adversary may aim to recover proprietary algorithms, replicate software functionality, bypass licensing mechanisms, or identify implementation details that provide a competitive advantage.
2) From an analyst's perspective, obfuscation hinders the examination of potentially harmful software. Security analysts may reverse engineer malware to determine its behavior, identify its propagation mechanisms, extract indicators of compromise, or develop detection and mitigation strategies. Analysts may also examine closed-source systems to identify vulnerabilities or verify security properties. In both cases, obfuscation increases the effort required to understand the program.

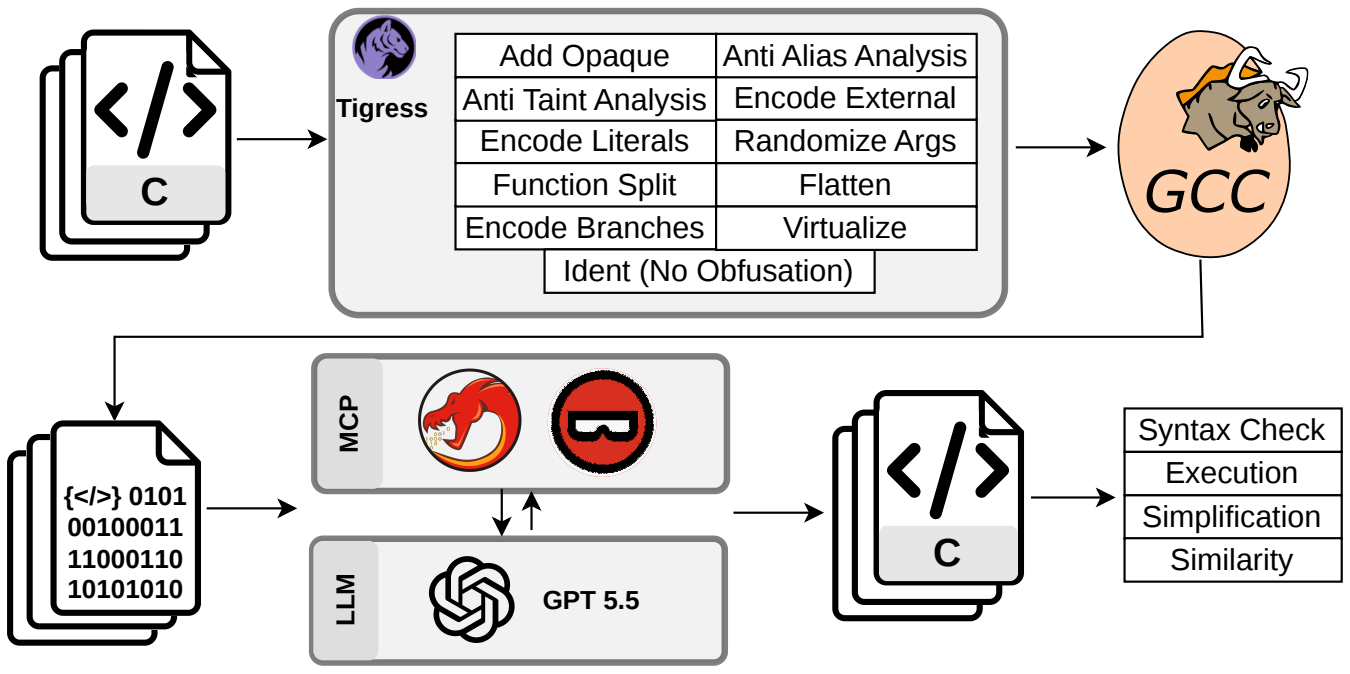

Figure 1: Overview of our methodology. Our dataset contains 40 programs, which we obfuscate with 10 Tigress [4] transformations. For some techniques, we use multiple options, resulting in a total of 18 distinct obfuscations per program. We then let Codex with GPT 5.5 reverse engineer the resulting binaries using Ghidra [14] and Binary Ninja [13].

For both perspectives, understanding the protection that obfuscation techniques provide in the age of LLMs is important. From an industrial perspective, this understanding supports the selection of obfuscation techniques that continue to resist LLM supported reverse engineering. From an analyst's perspective, it raises awareness of the limitations of LLMs and helps analysts identify errors in LLM generated reverse engineering results.

Our work does not consider obfuscation beneficial or harmful. Instead, their impact depends on the goals of the party applying or analyzing the obfuscation. Improving reverse engineering through LLMs can support security analysis, but it may also reduce the protection that obfuscation provides to software. Historically, obfuscation and program analysis have formed an arms race, in which advances in one area motivate corresponding advances in the other [1], [15].

## III. Methodology

Figure 1 provides a high-level overview of our methodology, which we describe in detail in the following subsections.

### *A. Dataset Creation*

We base our 40 C programs on textbook examples, e.g., programs that convert numbers, sort values, or compute hashes. We add `backdoor` functionality to each program: once the program receives a specific input, it prints `Backdoor triggered!`. We add this functionality for two reasons. First, the backdoor allows us to distinguish reconstructions that identify only the underlying algorithm from those that capture the complete program semantics, i.e., the LLM- reconstructed program may implement the expected algorithm but miss the backdoor. Second, it models the protection of specific assets in MATE settings [1], e.g., developers may want to protect licensing checks, while malware authors may want to conceal malicious functionality such as a backdoor.

*a) Obfuscation:* To obfuscate the programs, we use Tigress [4], a widely adopted source-to-source obfuscator [1]. For our dataset, we select 10 code transformation techniques that cover control-flow, data, function, and anti-analysis transformations. Each transformation provides several options. To keep the dataset size manageable and avoid benchmarking all Tigress options, we base our selection on the configurations evaluated by König et al. [16].

König et al. focus on disassembler performance and therefore exclude transformations such as literal encoding, argument randomization, and external call encoding. We added these transformations to our dataset because we expect they can confuse LLMs, e.g., renaming removes context for the LLM. Since König et al. provide no reference configurations for them, we use all the options documented on the Tigress website.

We further include an unobfuscated baseline,[1] resulting in a total of 18 variants per program. We compile each code file with GCC, using the optimization flag `-O3`, and remove symbol information with `-s`.[2] We select GCC as it is a widely used compiler for C programs, e.g., in a survey of 900 C developers, 82% reported regularly using GCC [17].[3]

We use `-O3` for two reasons. First, De Sutter et al. [1] emphasize the importance of realistic build configurations when benchmarking software obfuscation. Second, König et al. [16] show that the impact of compiler optimization depends on the obfuscation technique used. In particular, higher optimization levels can introduce indirect jumps, which may reduce analysis coverage. With these configuration settings, we obtain a dataset of 760 code files.

*b) Layered Obfuscation:* König et al. [16] previously showed that layering obfuscation techniques can improve protection against disassembly. To determine whether this effect also applies to LLM-based reverse engineering, we additionally evaluate combinations of two obfuscation techniques. We limit the evaluation to combinations of at most two techniques because the number of combinations grows exponentially with each additional layer.

## *B. LLM based Reverse Engineering*

For reverse engineering, we select two decompilers, Ghidra [14] and Binary Ninja [13], and one LLM, namely GPT 5.5 [18], which we access through Codex [19]. We connect both decompilers to Codex via MCP [20], [21] and instruct the LLM to reverse engineer each program using the prompt shown in Figure 2.

We select GPT 5.5 because it represents a frontier model at the time of running the evaluation (June 2026). Based on its benchmark performance, we expect our results to reflect the current capabilities of LLM-based reverse engineering. Further, we focus on evaluating a single LLM for two reasons. First, existing benchmarks regularly compare models across a broad range of tasks. We therefore expect relative performance differences between models to transfer, at least to some extent, to deobfuscation tasks. Second, each reverse engineering run requires substantial computational resources, and evaluating additional models would multiply the associated costs.

[1] Like König et al., we use Tigress `ident` as a baseline, which does not perform any obfuscation but still applies the same preprocessing steps as the obfuscation transformation, e.g., merging the code into a single C file.

[2] In one additional run, we retain the symbols to study their effect.

[3] Clang ranked second, mentioned by 44%.

````
You are a skilled C developer, skilled in code
↪ obfuscation and reverse engineering. I provide
↪  you with access via MCP to an obfuscated
↪ binary code, and your task is to output the
↪ deobfuscated C code, wrapped in three
↪ backticks (```). Note, only output
↪ deobfuscated code that compiles.
````

Figure 2: The prompt we use to instruct the LLM to reverse engineer a binary.

*a) Settings:* To assess whether the LLM achieves successful deobfuscation deterministically, we evaluate each single-layered obfuscated sample three times. In general, we execute all tasks with medium reasoning effort.

In addition, we perform an additional evaluation using the extra-high reasoning setting to assess its effect on successful deobfuscation. Further, we compile and analyze each single-layer obfuscation sample once, without stripping symbols, to study its effects on reverse engineering.

## *C. Reverse Engineering Quality Evaluation*

Consistent with the work of Chen et al. [12], we evaluate the LLM reverse engineering results based on four metrics: (1) syntactic correctness, (2) runtime behavior, (3) code simplification, and (4) code similarity to the unobfuscated code.

*a) Syntactic Correctness:* To study whether the model outputs well-formed C code, we pass the reconstructed sources to `gcc` in syntax-checking mode (`-fsyntax-only`). We ignore all warnings. Thus, the metric yields a Boolean value indicating whether the reconstructed source passes the syntax check.

*b) Semantic Correctness:* To test whether the reconstructed source code produced by the LLM preserves the functionality of the original code, we created ten test cases for each source file. Nine test cases cover execution behavior, e.g., printing an input string in reverse order. The final test case triggers the `backdoor` input, resulting in the output “Backdoor triggered!” rather than executing the actual functionality.

As with syntactic correctness, we treat runtime behavior as a Boolean metric and count all partially correct results as failures. We choose this strict evaluation because partially correct reconstructions can be dangerous in practice. A reconstruction that behaves correctly for most inputs may still hide subtle errors, making them difficult to detect and leading to incorrect conclusions. Additionally, it reduces the effect of hallucinated reconstructions. Since our programs implement well-known algorithms, e.g., sorting, hashing, and conversion, an LLM may recognize the algorithmic structure and produce a textbook implementation rather than reconstruct the actual program behavior. Such an output would pass regular test cases but fail the `backdoor` test.

*c) Code Simplification and Code Similarity:* Following the methodology of Chen et al. [12] for measuring reverse engineering quality, we evaluate the generated outputs using code simplification and code similarity metrics. Obfuscation typically increases program complexity by introducing additional operations and control flow structures. We therefore quantify program complexity using the Halstead length [22]. For a program $P$, the Halstead length is defined as

$$H(P) = N_{\mathrm{op}}(P) + N_{\mathrm{operand}}(P).$$

Let $P_{\mathrm{obf}}$ denote the obfuscated program and $P_{\mathrm{deobf}}$ the corresponding deobfuscated output. Following Chen et al. [12], we define the simplification score as

$$S(P_{\mathrm{obf}}, P_{\mathrm{deobf}}) = \frac{H(P_{\mathrm{obf}}) - H(P_{\mathrm{deobf}})}{H(P_{\mathrm{obf}})} = 1 - \frac{H(P_{\mathrm{deobf}})}{H(P_{\mathrm{obf}})}.$$

Larger values indicate stronger simplification, whereas values close to zero indicate little simplification. Negative values indicate that the deobfuscated output has a larger Halstead length than the obfuscated input.

Since Tigress requires a single C source code file, its preprocessing affects the simplification metric, as merging the source files also increases complexity. We therefore apply the same merging step to the deobfuscated code before computing the simplification metric.

To assess whether the deobfuscated output resembles the original unobfuscated program, we measure the similarity between $P_{\mathrm{deobf}}$ and the original reference program $P_{\mathrm{orig}}$ using CodeBLEU [23]. CodeBLEU incorporates programming-language-specific information, including weighted token matching, abstract syntax tree similarity, and data-flow similarity. The resulting score ranges from $0$ to $1$, where larger values indicate greater similarity between the deobfuscated and original programs in terms of content, syntactic structure, and data-flow relationships.

However, we do not expect the deobfuscated programs to fully resemble the original programs because compilation into assembly already removes or transforms source-level code information.

# IV. Results

In the following, we present and discuss our results. We first provide an overview of the dataset, then evaluate the protection that obfuscation provides against LLMs, analyze the effect of the selected disassembler, and finally examine the impact of the decompiler and the layered obfuscation.

## *A. Dataset Overview*

As a baseline, our dataset contains each of the 40 program without applying any obfuscation.[4] By applying each of the 18 obfuscation configurations individually, we obtain a dataset size of 760 samples. We further constructed 284 ordered pairs of distinct configurations, which resulted in 11,360 layered samples. We preserve the transformation order because applying the same two transformations in different orders produces structurally different code.

For the individual obfuscation configurations, Tigress successfully emits C code for 746 variants (98.2%). Fourteen configurations successfully output all 40 source files. The opaque predicate processes 36 source files. Both branch encoding results and both virtualization configurations each result in 39 source files.

For layered obfuscation, Tigress successfully output C code for 10,852 variants (95.5%). Compilation fails to produce an executable for 571 variants. The final layered dataset, therefore, contains 10,281 binaries (90.5%). Among the ordered configuration pairs, 149 successfully processed all 40 source files. However, six configuration pairs produced no valid binary because Tigress cannot combine the corresponding transformations in one run, e.g., configurations that apply multiple opaque predicate styles.

*a) Complexity:* Tigress obfuscations increase source code complexity. Across the generated single-layer C variants, the mean Halstead length increases from 46,748.45 to 56,959.15, representing a 21.86% increase. Similarly, the mean number of lines of code increases from 1,002.85 to 1,419.07 (41.5%). For the two-layer variants, the mean Halstead length reaches 64,954.91, while the mean number of lines of code reaches 1,873.77. Compared with the non-obfuscated source files, these values represent increases of 38.94% and 86.84%, respectively.

## *B. Obfuscation Protection Against LLMs*

To study *RQ1: To what extent does obfuscation still protect native binaries against LLM-based reverse engineering?*, we first analyze the overall performance and then examine how individual obfuscation techniques affect it.

*1) Overall Reverse Engineering Performance:* Table I provides an overview of the reverse engineering performance. In this section, we average results across both Ghidra and Binary Ninja. In Section IV-C, we further analyze both decompilers separately and discuss their differences and similarities. Unless specified explicitly, medium execution refers to the last execution run (medium 3).

*a) Syntax and Execution:* The C code returned by the LLM passed the syntax check in nearly all cases. For the non-obfuscated samples, all outputs passed the syntax check, while the success rate for the obfuscated samples ranged from 99.1% to 99.9%. In the remaining cases, the LLM did not output any code.

The execution results, which require all nine functional test cases and the backdoor test case to pass, show more differences.

[4] Using Tigress `ident` option.

Table I: Result overview, *Syn.* denotes the percentage of syntactically correct reconstructed binaries, and *Exec.* the percentage that pass all functional test cases. *Simi.* measures the similarity between the reconstructed and original source code on a scale from 0 to 1, while *Simp.* denotes the fraction of complexity removed by the LLM.

| | | Syn. | Exec. | Simi. | Simp. |
|---|---|---|---|---|---|
| Baseline | Medium 1 | 80 (100.0%) | 70 (87.5%) | 0.283 | 0.169 |
| | Medium 2 | 80 (100.0%) | 68 (85.0%) | 0.281 | 0.161 |
| | Medium 3[a] | 80 (100.0%) | 68 (85.0%) | 0.286 | 0.159 |
| | Extra-high | 80 (100%) | 74 (92.5%) | 0.296 | 0.158 |
| | Symbols | 79 (98.8%) | 70 (87.5%) | 0.320 | 0.181 |
| Obfuscated | Medium 1 | 1,397 (99.8%) | 1,098 (78.4%) | 0.298 | 0.306 |
| | Medium 2 | 1,398 (99.9%) | 1,117 (79.8%) | 0.298 | 0.311 |
| | Medium 3[a] | 1,397 (99.8%) | 1,097 (78.4%) | 0.298 | 0.309 |
| | Symbols (medium) | 1,400 (100%) | 1,084 (77.4%) | 0.337 | 0.312 |
| | Extra-high | 1,388 (99.1%) | 1,284 (91.7%) | 0.305 | 0.308 |
| | Two-layer (medium) | 20,496 (99.7%) | 14,608 (71.0%) | 0.307 | 0.390 |

[a] Unless specified otherwise, medium references the last execution run.

Table II: Detailed results of the executed test cases. $F.$ denotes the functional test cases, which we consider successful only if all tests pass, while $B.$ denotes the backdoor test case. $F. \setminus B.$ denotes cases in which the functional test cases succeed but the backdoor fails, while $B. \setminus F.$ denotes the opposite.

| | | $F.$ | $B.$ | $F. \cap B.$ | $F. \setminus B.$ | $B. \setminus F.$ |
|---|---|---|---|---|---|---|
| Baseline | Medium 1 | 95.0% | 88.8% | 87.5% | 7.5% | 1.2% |
| | Medium 2 | 93.8% | 87.5% | 85.0% | 8.8% | 2.5% |
| | Medium 3[a] | 93.8% | 87.5% | 85.0% | 8.8% | 2.5% |
| | Extra-high | 98.8% | 92.5% | 92.5% | 6.2% | 0.0% |
| | Symbols | 97.5% | 88.8% | 87.5% | 10.0% | 1.2% |
| Obfuscated | Medium 1 | 87.9% | 81.6% | 78.4% | 9.5% | 3.2% |
| | Medium 2 | 88.4% | 83.4% | 79.8% | 8.6% | 3.6% |
| | Medium 3[a] | 86.9% | 82.5% | 78.4% | 8.6% | 4.1% |
| | Symbols (medium) | 89.0% | 82.9% | 77.4% | 11.6% | 5.5% |
| | Extra-high | 97.4% | 92.1% | 91.7% | 5.7% | 0.4% |
| | Two-layer (medium) | 79.7% | 76.8% | 71.0% | 8.6% | 5.7% |

[a] Unless specified otherwise, medium references the last execution run.

For the non-obfuscated samples, the LLM passed all test cases in 85%-87.5% of the medium effort runs and 92.5% of the extra-high effort runs. For the obfuscated sample, the execution rate drops to 78.4%-79.8% under medium effort and 91.7% under extra-high effort.

*b) Similarity and Simplification:* The CodeBLEU similarity metric indicates low to moderate similarity between the original and reverse engineered code. Since we observe similarly low scores for the unobfuscated baseline, compilation itself may remove substantial structural information, thereby limiting the achievable similarity to the original source code. In addition, our dataset includes well-known algorithms with numerous textbook implementations. The LLM may therefore reconstruct functionally equivalent implementations that differ structurally from the original code, further reducing CodeBLEU similarity.

The LLM achieves some simplification even for the baseline runs, with values between 0.158 and 0.181, while the obfuscated samples reach higher values between 0.306 and 0.390, indicating that the LLM effectively removes complexity introduced by the obfuscation.

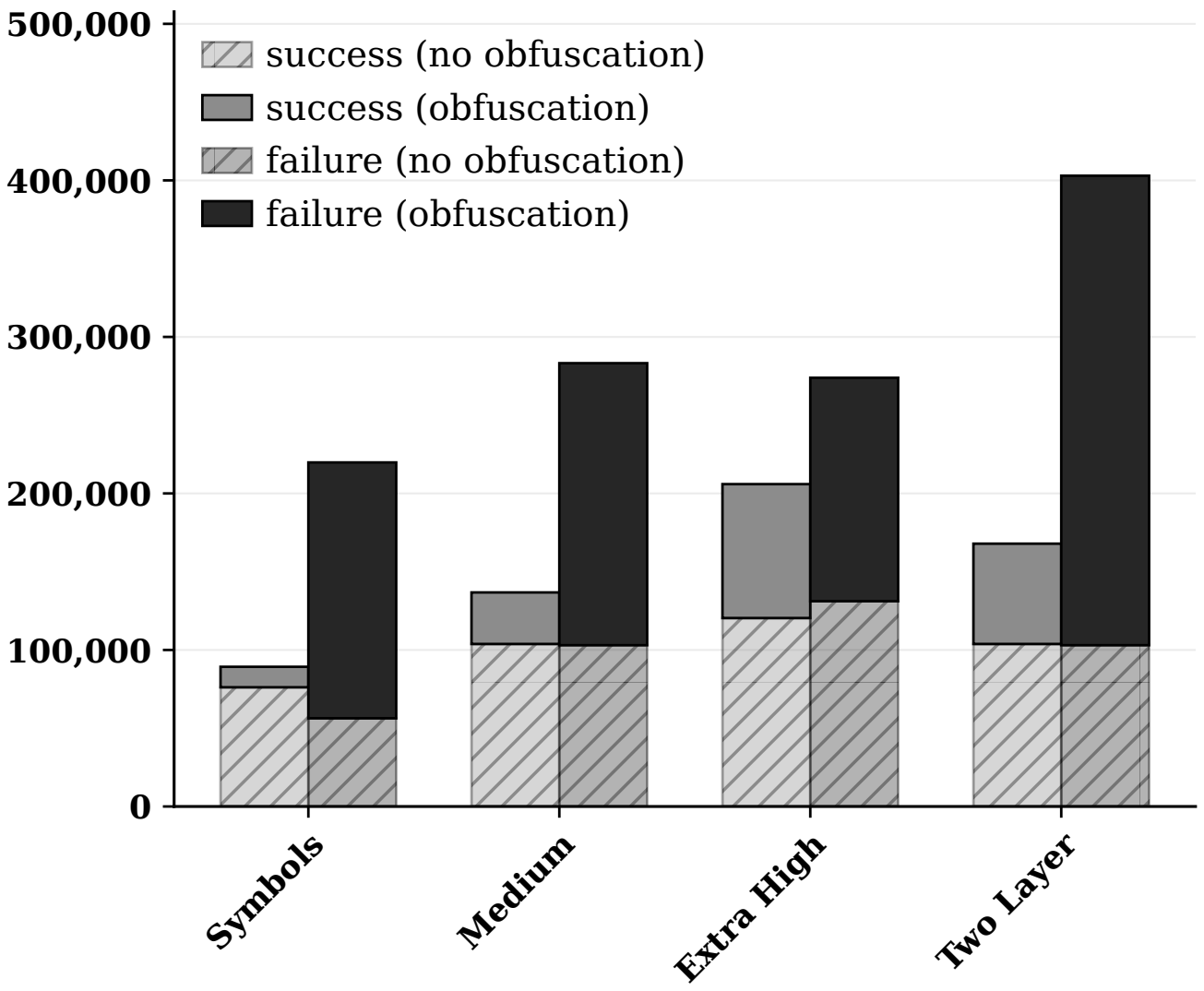

Figure 3: Average token usage per execution, separated into reconstructed programs that compile and pass all test cases and those that fail at least one condition. The lighter areas show the unobfuscated baseline.

Table III: Semantically successfully deobfuscated programs, across the three medium executions. We count each obfuscated program as one task. The 0/3 column represents the programs that resisted all three attempts.

| | Tasks | 0/3 | 1/3 | 2/3 | 3/3 |
|---|---|---|---|---|---|
| Ghidra | 740 | 77 (10.4%) | 61 (8.2%) | 96 (13.0%) | 506 (68.4%) |
| Binary Ninja | 740 | 92 (12.4%) | 64 (8.6%) | 69 (9.3%) | 515 (69.6%) |
| Both | 1480 | 169 (11.4%) | 125 (8.4%) | 165 (11.1%) | 1021 (69.0%) |

*c) Token Cost:* Figure 3 shows the average token cost per execution. Overall, successful deobfuscation runs require fewer tokens than runs in which the LLM fails to reconstruct program logic. Obfuscation amplifies this difference. For the unobfuscated baseline, successful and failed runs have similar token costs. In contrast, when considering only obfuscated samples, failed runs consume more than twice as many tokens as successful runs, except for the extra-high configuration.

One explanation for this behavior is that obfuscation increases complexity and removes structural information, which requires more reasoning and exploration before the LLM can produce a solution. If the LLM fails to recognize the program's functionality, it requires additional reasoning and exploration, thereby increasing the token cost without necessarily converging to a correct solution.

*d) Consistency:* Since LLMs generate responses non-deterministically [24], repeated queries do not necessarily produce identical outputs. To assess the consistency of the reverse engineering results, we repeated the measurements with medium reasoning three times on the obfuscated dataset.

The three runs yield nearly identical syntax pass rates, ranging from 99.8% to 99.9%, and execution pass rates, ranging from 78.5% to 79.4%. The similarity and simplification scores also remain consistent across all three executions.

Despite similar aggregate rates, outcomes vary across individual reverse engineering tasks. We define a task as the combination of a given decompiler and a binary. Across the three runs, the pipeline consistently succeeded for 69% of the tasks and consistently failed for 11.4%. For the remaining tasks, it succeeded in two of the three runs for 11.1% of tasks and in only one run for 8.4% of tasks, as shown in Table III.

In a MATE setting, an analyst can retry the reverse engineering task multiple times and thereby increase the likelihood that the LLM eventually succeeds. Thus, these variations might be less problematic. Nevertheless, they increase the time and resources required.

*e) Symbols:* Counterintuitively, the LLM performed worse regarding the execution rate on binaries that retained their symbols. One possible explanation is that the additional symbol information allows the LLM to recognize the implemented algorithm or backdoor functionality earlier, which may cause it to focus on the identified functionality rather than inspect the complete program behavior. For example, on the dataset with symbols, the LLM achieved a functional success rate of 89.5%, outperforming all three medium runs, which ranged from 87.6% to 88.6%. Considering only the backdoor test case, it also outperformed two of the three medium runs, with 83.2% compared to 82–83.6%. However, when considering the overall success rate, $F \cap B$, binaries with symbols achieved the lowest performance, with 78% compared to 78.7–80.1% for the medium runs, see Table II.

The assumption that symbol information leads the LLM to reach faster but potentially incomplete conclusions is further supported by the average token usage. Successful cases with symbols use 34.75% fewer tokens than the medium run without symbols, while failed cases use 22.39% fewer tokens.

*2) Obfuscation Techniques:* Figure 4 shows the performance of each obfuscation configuration for the medium (shown as gray bars), and extra-high (displayed as black bars) execution. Unless specified otherwise, we report only the last medium reasoning execution to simplify the presentation. As discussed above, the individual medium executions yield similar results. Reporting a single execution also makes the medium reasoning setting directly comparable to other configurations for which we performed only one execution.

With the medium reasoning setting, all configurations except `encode literals`, `flatten indirect`, and the two `virtualization` variants achieve execution rates close to the unobfuscated baseline of 85%.

`Encode literals` reduces the execution rate under medium reasoning effort to 63.7%. By encoding constants and strings, this transformation removes information that may reveal the implemented algorithm or backdoor condition. However, extra-high reasoning effort compensates for this information loss, increasing the pass rate to 91.2%, close to the corresponding unobfuscated baseline of 92.5%.

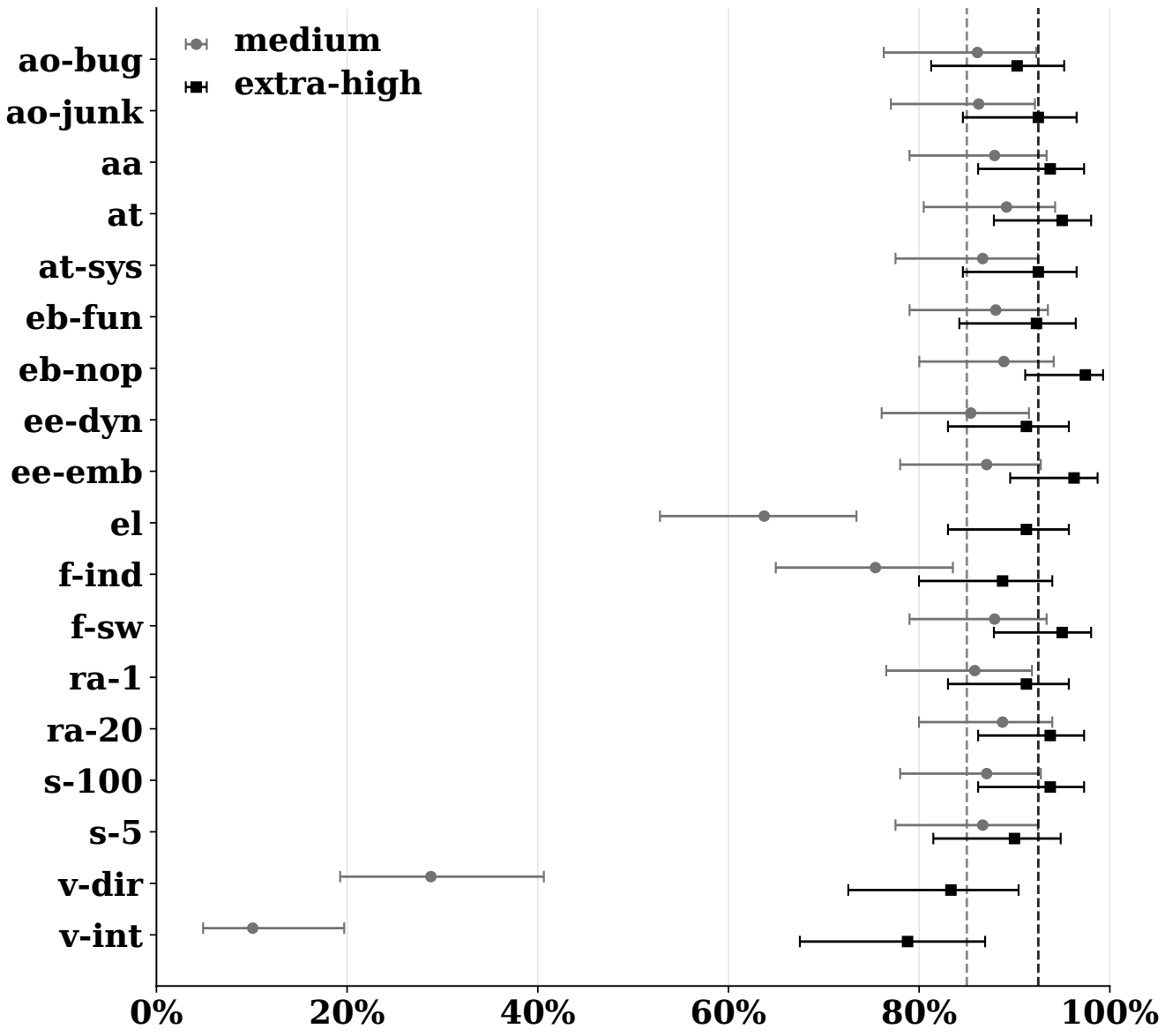

Figure 4: Execution pass rate per Tigress transformation for one-layer obfuscation, averaged over both decompilers. Gray denotes medium reasoning effort, and black extra-high effort. Horizontal bars are 95% confidence intervals. The vertical lines mark the corresponding non-obfuscated baselines (medium 85%; extra-high 92.5%). Abbreviations: *ao: add opaque, aa: anti alias analysis, at: anti taint analysis, eb: encode branches, ee: encode external, el: encode literals, f: flatten, ra: randomize arguments, s: split, v: virtualize.*

`Virtualization` provides stronger protection. At medium reasoning effort, `direct` and `interpolation` based virtualization reduce the execution pass rate to 28.8% and 10.1%, respectively. These transformations replace the original operations and control flow with a virtual instruction set, a dispatcher, and an interpreter. The LLM must therefore recover both the semantics of the interpreter and the behavior of the encoded program. In contrast, the other transformations preserve a more direct correspondence between the decompiler output and the original program semantics.

Increasing the reasoning effort substantially improves results for both `virtualization` variants, raising their execution pass rates to 78.8% and 83.3%, respectively. Overall, these results show that additional reasoning enables the LLM to recover even code concealed through virtualization.

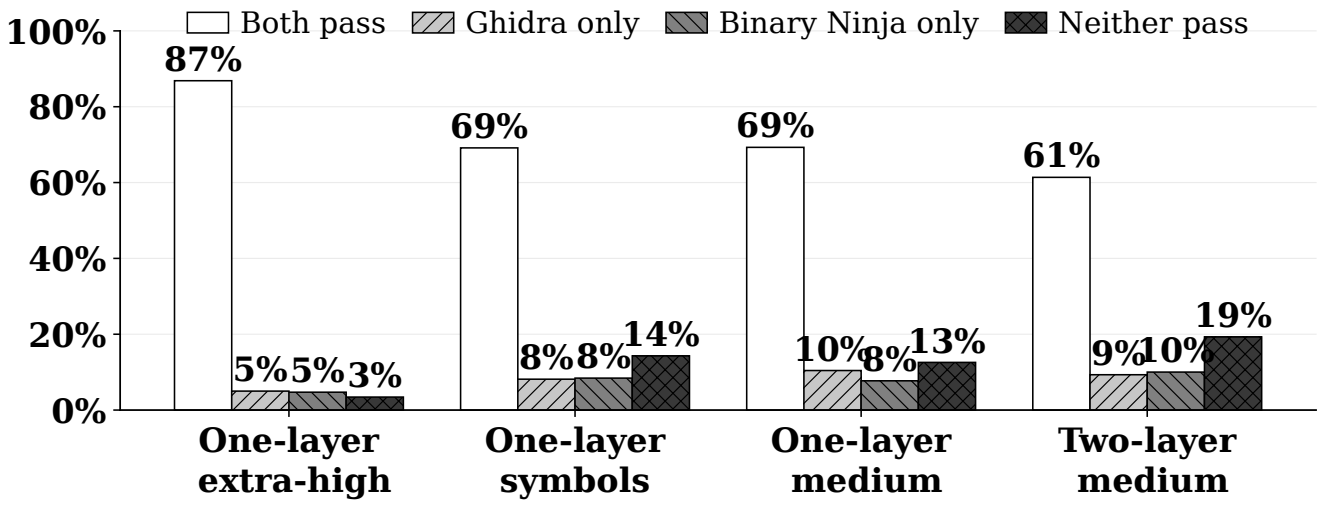

Figure 5: Execution performance of reverse engineered binaries on identical tasks with Ghidra and Binary Ninja.

***Takeaways***

To answer RQ1: *To what extent does obfuscation still protect native binaries against LLM-based reverse engineering?*, we showed:

- Obfuscation increases the cost of LLM-based reverse engineering by requiring more reasoning tokens;
- Symbols reduce the LLM's reasoning effort, but can also lead to worse results when the model reaches conclusions too early;
- With extra-high reasoning effort, only virtualization significantly reduces the LLM's reverse engineering performance.

## *C. Influence of Disassembler Choice*

To answer *RQ2: How does the choice of decompiler affect LLM-based reverse engineering results?*, we first compare the overall success rates across decompilers. We then examine how each decompiler performs for individual obfuscation configurations and analyze the resulting token costs and the MCP functions that the LLM invokes.

## *D. Reverse Engineering Quality*

Considering the overall reverse engineering quality, both decompilers perform similarly across all settings. Both configurations produce syntactically valid code in nearly all cases, with syntax pass rates ranging from 99.1% to 99.9%. With medium reasoning effort, Ghidra achieves a 79.3% execution pass rate, while Binary Ninja reaches 78.4%. Under extra-high reasoning effort, these rates increase to 91.9% and 91.6%, respectively. For two-layer obfuscation, Binary Ninja achieves an execution pass rate of 71.4%, compared to 70.7% for Ghidra.

*a) Token Usage and MCP Calls:* Although the LLM achieves similar reconstruction quality with both decompilers, it incurs substantially different token costs. With medium reasoning effort, Binary Ninja consumes an average of 101,313 tokens, compared to 251,097 tokens for Ghidra, a reduction of 59.7%. With extra-high reasoning effort, Binary Ninja has an average token cost that is 50.8% lower, and for two-layer obfuscation, it is 49% lower.

A main reason for Ghidra's higher token usage could be the additional functionality exposed through MCP. In total, the Ghidra MCP server exposes 251 functions, whereas the Binary Ninja MCP server exposes only 56. This substantially larger interface increases the amount of MCP schema information provided to the LLM.

Table IV: Top 8 MCP functions called by the agent per decompiler backend. *Tasks* is the fraction of reverse engineering tasks in which the LLM called the function at least once. *Calls* show the fraction of function calls compared to the total number. In total Binary Ninja MCP [21] exposes 56 functions, while Ghidra MCP [20] exposes 251.

| | | **Medium** | | **Extra-high** | | **Two-layer** | |
|---|---|---|---|---|---|---|---|
| | | **Tasks** | **Calls** | **Tasks** | **Calls** | **Tasks** | **Calls** |
| Binary Ninja | fetch_disassembly | 90.0% | 24.1% | 99.6% | 23.7% | 91.2% | 25.6% |
| | decompile_function | 100.0% | 22.9% | 100.0% | 22.6% | 100.0% | 23.3% |
| | make_function_at | 9.5% | 13.8% | 8.5% | 8.1% | 15.6% | 16.3% |
| | get_data_decl | 49.6% | 7.1% | 49.6% | 4.4% | 53.5% | 5.4% |
| | list_methods | 100.0% | 6.6% | 99.9% | 3.7% | 100.0% | 4.9% |
| | get_binary_status | 99.1% | 6.5% | 100.0% | 3.5% | 98.6% | 4.7% |
| | hexdump_address | 27.4% | 6.2% | 44.1% | 5.2% | 38.3% | 7.4% |
| | list_strings | 58.8% | 3.8% | 96.9% | 3.4% | 66.2% | 3.2% |
| | Other (17 tools) | 65.3% | 9.1% | 97.0% | 25.3% | 73.8% | 9.2% |
| Ghidra | decompile_function | 94.9% | 20.6% | 100.0% | 18.4% | 97.0% | 21.7% |
| | disassemble_bytes | 93.4% | 10.0% | 99.7% | 5.4% | 95.1% | 10.0% |
| | create_function | 64.1% | 8.0% | 65.3% | 7.5% | 74.9% | 9.3% |
| | read_memory | 53.5% | 7.7% | 85.8% | 8.6% | 59.2% | 9.4% |
| | list_functions_enhanced | 100.0% | 6.9% | 100.0% | 3.9% | 100.0% | 6.1% |
| | disassemble_function | 70.3% | 6.8% | 95.3% | 6.8% | 70.1% | 6.6% |
| | inspect_memory_content | 71.2% | 5.8% | 78.4% | 4.1% | 66.5% | 5.4% |
| | list_strings | 82.8% | 5.7% | 99.7% | 3.6% | 80.0% | 4.9% |
| | Other (38 tools) | 100.0% | 28.4% | 100.0% | 41.1% | 100.0% | 26.4% |

Table IV provides further details on the MCP functionality used by the LLM. Both rely heavily on decompilation and disassembly functions. The LLM invokes Binary Ninja's `decompile function` in every task and `fetch disassembly` in 90% of the tasks, while for Ghidra it invokes `decompile function` in 94.9% and `disassemble bytes` in 93.4% of the tasks.

*b) Complementary Task Outcomes:* Considering individual tasks and obfuscation configurations reveals larger differences. Figure 5 shows that, under medium reasoning effort, both decompilers produce a correct reconstruction for 69% of the binaries. Ghidra succeeds exclusively for 10% of the binaries, while Binary Ninja succeeds exclusively for 8%. Consequently, at least one backend succeeds for 87% of the binaries, compared with an execution pass rate below 80% for either backend individually. The execution on the other datasets shows a similar pattern.

However, these backend-specific successes do not necessarily indicate systematic differences between the decompilers. Across the three medium executions, the LLM succeeds in only one or two attempts for 19.5% of the tasks, as shown in Table III. This run-to-run variation is comparable to the disagreement between the two backends under a medium level of reasoning effort. Thus, both repeated sampling and backend diversity increase the overall coverage of successful reconstructions.

Nevertheless, we also observe obfuscation-technique-specific differences. Ghidra performs substantially better on `virtualize direct`, reaching a success rate of 39.4% compared with 18.2% for Binary Ninja. Ghidra also achieves higher rates on `virtualize interpolation`, with 13.1% compared with 7.1%, and on `encode external dynamic`, with 89.2% compared with 81.7%.

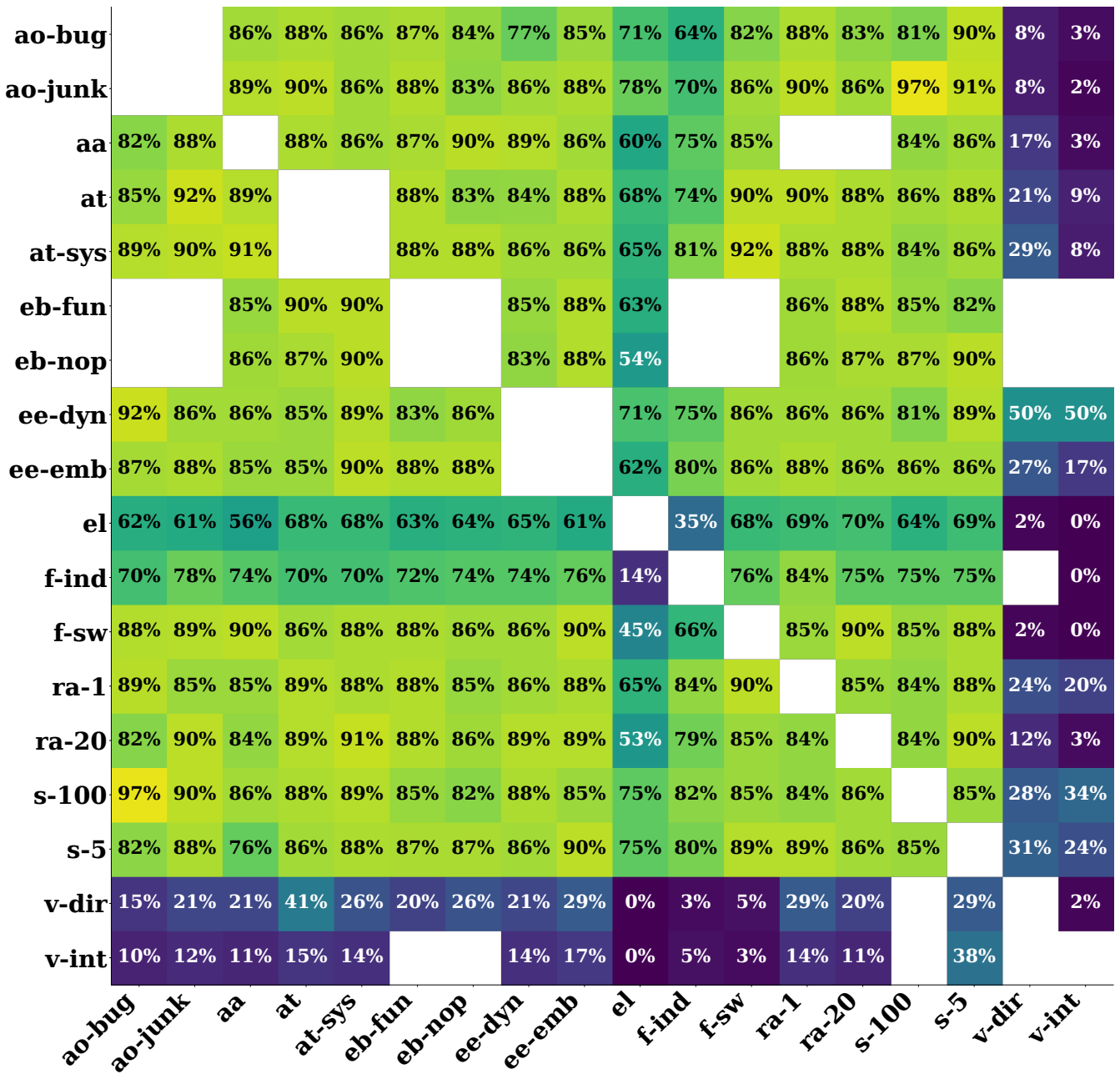

Figure 6: Execution pass rates for two-layered obfuscation configurations under medium effort, averaged across both decompilers. Rows denote the first, inner layer, while columns denote the second, outer layer. Each cell reports the execution pass rate as a percentage. For comparison, the single-layer `ident` configuration achieves 82.8%. Blank cells indicate configuration pairs absent from the dataset because Tigress cannot apply the corresponding obfuscations in combination.

In contrast, Binary Ninja performs better on `encode literals`, reaching 70.8% compared with 56.7% for Ghidra. Binary Ninja also outperforms Ghidra on `randomize arguments` and `encode branches (branch functions)` by 5.9% and 5.1%, respectively.

***Takeaways***

To answer *RQ2: How does the choice of decompiler affect LLM-based reverse engineering results?*, we showed:

- Binary Ninja and Ghidra achieve similar overall performance;
- the two decompilers complement each other, as individual obfuscation techniques favor one backend over the other;
- the main difference lies in the token cost per task, with Ghidra requiring substantially more tokens.

## *E. Layering Obfuscation Techniques*

To answer *RQ3: How does layering obfuscation techniques affect LLM-based reverse engineering results?*, we evaluate all ordered combinations of two distinct obfuscation configurations that produce compilable and executable source code. We preserve the order of transformations because the second operates on the output of the first. Consequently, applying configuration $A$ followed by configuration $B$ can produce a different binary than applying $B$ followed by $A$.

*a) Overall Performance:* Overall, layering increases protection against LLM-based reverse engineering. Under medium reasoning effort, the average execution pass rate decreases from 78.4% for single-layer configurations to 71% for two-layer configurations, while the syntax pass rate remains nearly unchanged at 99.7%. The two-layer configuration also yields the highest simplification score, increasing from 0.309 for one layer to 0.39 for two layers. Indicating that the LLM again removes complexity from the additional layer.

Figure 6 shows that the effect of layering depends strongly on the selected transformations. Most combinations of opaque predicates, anti-analysis transformations, branch encoding, argument randomization, and function splitting retain execution pass rates above 80%. Thus, combining two transformations that individually provide limited protection generally does not yield substantially stronger protection when layered.

Virtualization again reduces LLM performance the most. Five obfuscation pairs that include `virtualization` reduce the execution rate to 0%, and all of them combine virtualization with `encode literals` or a flattening configuration.

In some cases, layering also provides strong protection without virtualization. Applying `flatten indirect` first and `encode literals` second reduces the execution pass rate to 14%, whereas the reverse order reaches 35%. This difference shows that transformations targeting complementary sources of information can substantially reinforce each other and show strong non-commutative behavior.

*b) Independence and Ordering:* To distinguish complementary interactions from the effect of merely adding another transformation, Figure 7 compares the observed execution pass rate, $p(A, B)$, with the rate predicted under independent composition, $p_{\text{ind}}(A, B) = p(A) \cdot p(B)$, where $p(A)$ and $p(B)$ denote the corresponding one layer execution pass rates. Points below the diagonal indicate that a combination provides stronger protection than independent composition predicts, whereas points above the diagonal indicate diminishing returns.

Only 10.8% of all ordered pairs fall below the diagonal. This fraction differs substantially between pairs with and without virtualization. Among pairs that contain virtualization, 44.6% fall below the independent prediction, compared with only 2.3% of pairs without virtualization. Thus, most transformations provide less than multiplicative protection when combined, potentially because they conceal overlapping program structures, thereby adding only limited complementary protection.

Pairs that contain virtualization exhibit a substantially wider range of interactions. Some combinations reduce the execution pass rate far below the independent prediction, whereas others provide less protection than expected.

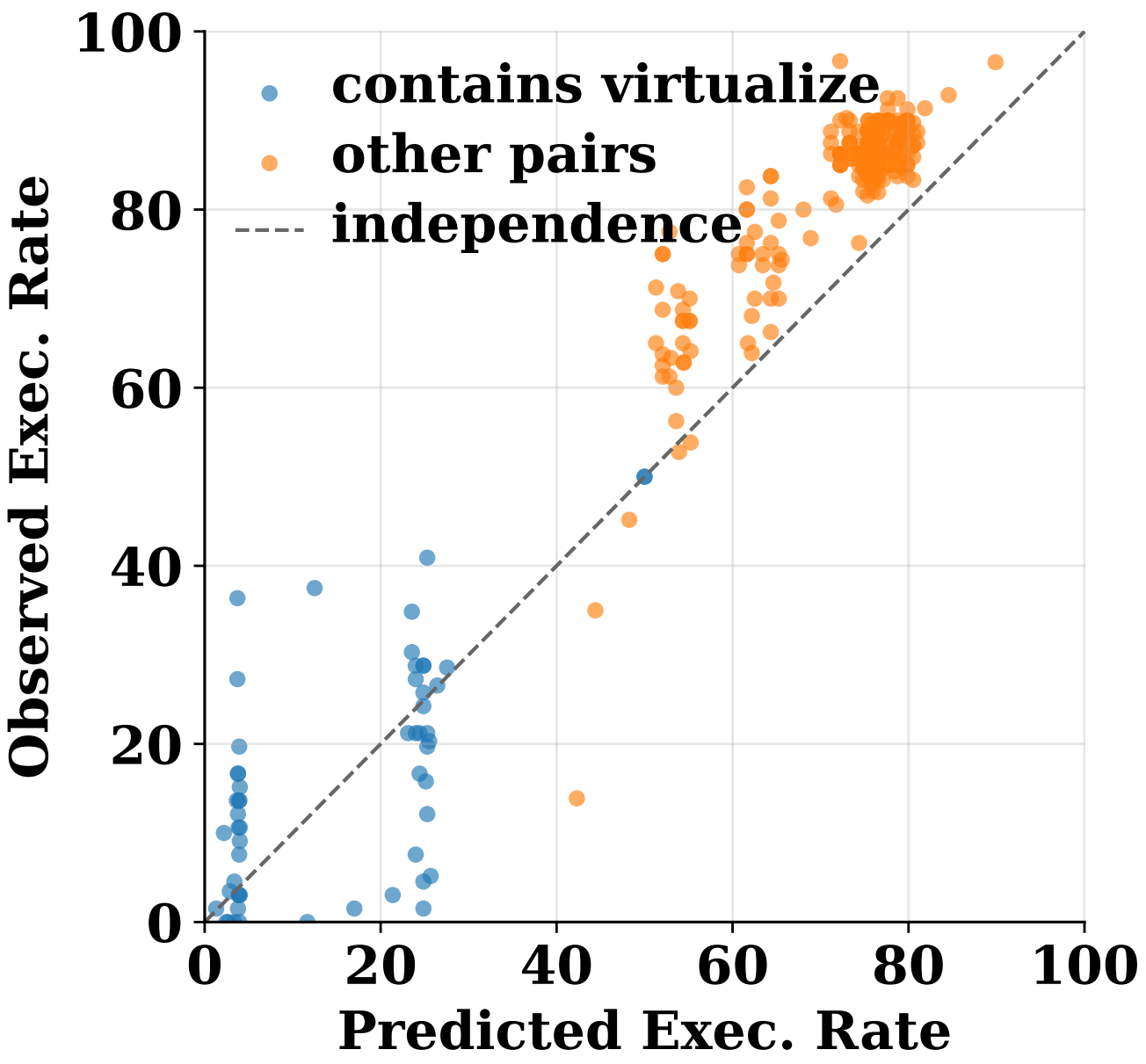

Figure 7: Observed execution rates for two-layer configurations compared with the rates predicted under independent composition, $p_{\text{ind}}(A, B) = p(A) \cdot p(B)$. Here, $p(A)$ and $p(B)$ denote the one-layer execution pass rates under medium reasoning effort. Points below the diagonal indicate that the layered configuration provides stronger protection than independent composition predicts. The x-axis shows the predicted execution rate, while the y-axis shows the observed execution rate.

The order of transformation further affects the resulting protection. Applying `encode external dynamic` before `virtualize interpolation` yields an execution pass rate of 50%, whereas the reverse order reduces it to 14%. Similarly, applying `encode external dynamic` before `virtualize direct` yields 50%, compared with 21% for the reverse order.

These asymmetries highlight the noncommutative nature of layered obfuscation. The outer transformation operates on code that the inner transformation has already modified, thereby determining which structures remain visible in the final binary. Depending on the combination, it can reinforce the first transformation, conceal complementary information, or reorganize the program into a representation that the LLM can analyze more easily. Effective layering, therefore, requires selecting not only the transformations but also their order of application.

***Takeaways***

To answer *RQ3: How does layering obfuscation techniques affect LLM-based reverse engineering results?*, we showed:

- layering two obfuscation techniques reduces the execution pass rate from 78.4% to 71% under medium reasoning effort;
- combinations without virtualization generally provide less protection than independent composition predicts, whereas combinations with virtualization yield the strongest additional protection;
- the selected techniques and their application order determine the resulting protection, as some combinations reduce the execution pass rate to 0%, while reversing the order changes the pass rate by up to 36 percentage points.

## V. Limitations and Future Work

To avoid a combinatorial explosion of configurations, we fixed the compiler (GCC), the compilation flags (`-O3 -s`), and the target architecture (`x86_64`). Although we selected these settings to reflect practical deployment scenarios used in related work [16], alternative configurations may affect the results. Future work could therefore evaluate the findings across different compilers, compilation flags, and architectures.

While layering decreases LLM reverse engineering performance, future work could measure the effect of further increasing the number of layers.

Building on our analysis, additional reverse engineering frameworks could be integrated, and different integration strategies tested, e.g., via programming APIs rather than MCP configuration.

LLMs are evolving rapidly, and new frontier models will outperform the model evaluated in our work. Future work could therefore reproduce our experiments with newer models to assess whether the observed effects persist. Such evaluations could also include open-weight models to compare closed frontier models with increasingly capable open and locally deployable alternatives.

## VI. Related Work

*a) Code Obfuscation:* Prior work on code obfuscation proposed new obfuscation transformations [2] and developed techniques for simplifying protected code [6]. Collberg et al. [25] introduced a taxonomy of obfuscating transformations and defined potency, resilience, stealth, and cost as core dimensions for evaluating the strength of their protection. De Sutter et al. [1] systematically reviewed 571 software protection papers and identified recurring methodological weaknesses in attacker models, data sets, build configurations, and strength measurements. Their findings emphasized the need for realistic threat models and representative evaluation settings. Other studies investigated how obfuscation affects human program comprehension and the ability of analysts to reverse engineer and deobfuscate protected code [26], [27], [28], [29].

Our work builds on this research by evaluating existing obfuscation techniques in a binary analysis setting. In contrast to prior studies that focused on human analysts, we examine the ability of LLMs to reverse engineer protected programs.

*b) Disassembler and Decompilation Measurements:* Prior work studied disassembler accuracy across architectures, compiler configurations, and obfuscation settings [16], [30], [31]. Pang et al. [30] analyzed the heuristics employed by widely used disassemblers and showed that their design choices introduce tradeoffs between correctness and coverage. To enable precise and reproducible measurements, Pang et al. [31] later introduced OracleGT, which derives ground truth information directly from compiler information across multiple architectures. Similarly, Wijayadi et al. [32] studied ground-truth generation for disassembler evaluation. In contrast to Pang et al. [31], their work proposed an approach that derives ground truth from execution traces instead of compiler information. Building on OracleGT, König et al. [16] evaluated disassembler performance on obfuscated binaries.

In contrast to our work, these studies did not investigate how disassembler accuracy affects the ability of LLMs to reverse engineer obfuscated binaries.

*c) LLM-based Reverse Engineering:* With the growing popularity of LLMs, prior work also investigated their capabilities for reverse engineering and decompilation. Pelayo-Benedet et al. [33] compared intermediate representations produced by Binary Ninja and showed that the selected representation affected both the functional correctness and recompilability of reconstructed code produced by LLMs. Nishizaka et al. [34] approached the problem from a defensive perspective and investigated how to construct reverse engineering challenges that resisted LLMs.

Other work integrated LLMs into decompilation workflows. For example, Hu et al. [35] introduced DeGPT, which used an LLM to simplify decompiler output, recover identifiers, and augment the resulting code with explanatory information. Tan et al. [36] trained specialized language models to generate source code directly from binary representations. Xie et al. [37] combined program analysis with specialized LLMs to recover variable names, types, and data structures from binaries. These approaches aim to improve the readability, structural quality, or semantic accuracy of reconstructed code. In contrast, we study whether common obfuscation transformations prevent frontier LLMs from reconstructing syntactically correct and functional source code.

Fang et al. [38] evaluated LLMs across several code analysis and deobfuscation tasks and demonstrated their potential to automate activities that traditionally required substantial manual effort. The DecBench leaderboard studied how accurately decompilation approaches recovered source code and showed that LLMs outperforms conventional decompilers included in the benchmark [10]. Chen et al. [12] introduced a benchmark for evaluating the deobfuscation capabilities of LLMs on obfuscated JS programs and showed that current models could recover program behavior across several obfuscation techniques. Beste et al. [39] investigated source-to-source deobfuscation with LLMs and also used Tigress for their sample set generation.

Unlike these studies, which focused either on general decompilation or on obfuscated source code, we examined a setting that more closely reflects real-world software distribution, in which vendors ship compiled obfuscated binaries.

## VII. Conclusion

In this paper, we analyzed whether obfuscation can still protect binaries when an analyst combines a frontier LLM with modern decompilers. Therefore, we constructed a benchmark of 40 C programs with hidden backdoor functionality, applied 18 Tigress configurations individually and in pairs, and connected GPT 5.5 to Ghidra and Binary Ninja through MCP. The model produced syntactically valid C code in almost all cases. Also, it reconstructed functionally equivalent programs for 91.7% of the single-layer obfuscated binaries with extra-high reasoning.

Virtualization provided the strongest protection. Even with extra-high reasoning effort, it reduced the execution pass rate to 78.8%, whereas most other transformations approached the unobfuscated baseline. Ghidra and Binary Ninja achieved comparable aggregate success rates, but Binary Ninja consumed up to 59.7% fewer tokens than Ghidra. Their complementary task outcomes further show that an adversary can improve coverage by repeating an analysis or switching decompiler backends. Layering reduced the medium effort execution pass rate from 78.4% to 71%. At the same time, our results show that the selected combination of obfuscation techniques and their application order determines the resulting protection.

Overall, our results show that obfuscation raises analysis cost rather than providing a reliable barrier to program reconstruction. Consequently, evaluations of software protection mechanisms should consider concrete combinations of transformations against current LLM- assisted reverse engineering workflows, rather than relying on the assumed strength of individual transformations or symbol stripping alone.

## Ethical Considerations

Our work does not raise ethical concerns. Although we demonstrate the capability of LLMs to reverse engineer obfuscated code, we evaluate this capability exclusively on benchmark samples we created, rather than on closed-source software. While our paper systematically evaluates and quantifies the capabilities of LLMs to analyze obfuscated binaries, the broader potential of LLMs as a powerful tool for information security has already received public attention, particularly following discussions surrounding Anthropic's Mythos and Fable models [40], [41].

## LLM Usage

Beyond the reverse engineering experiments with LLMs described in this paper, we used Grammarly[5] and ChatGPT[6] for grammar assistance. Additionally, we used Codex[7] for coding assistance. We carefully reviewed all AI-generated output before incorporating it into the paper or codebase.

[5] https://www.grammarly.com/

[6] https://chatgpt.com/

[7] https://chatgpt.com/codex/